\documentclass[sigconf,nonacm,balance=false]{acmart}
\AtBeginDocument{%
  }

\setcopyright{none}

\usepackage{enumitem}
\usepackage{threeparttable}
\usepackage{pifont}
\usepackage{multirow}
\usepackage{makecell}

\usepackage{tabularx}

\usepackage{booktabs}
\usepackage{array}
\usepackage{pifont}
\usepackage{xcolor}

\usepackage{adjustbox}

\newcommand{\apptablesingle}{%
  \small
  \setlength{\tabcolsep}{4pt}%
  \renewcommand{\arraystretch}{1.08}%
}

\newcommand{\apptablestandard}{%
  \scriptsize
  \setlength{\tabcolsep}{4pt}%
  \renewcommand{\arraystretch}{1.08}%
}

\usepackage{tcolorbox}
\tcbset{colback=white, colframe=black, boxrule=0.6pt, arc=1pt, left=6pt, right=6pt, top=6pt, bottom=6pt}

\definecolor{lightpurple}{RGB}{230, 224, 244}
\definecolor{lightorange}{RGB}{255, 236, 214}

\usepackage{times}
\usepackage{latexsym}
\usepackage[T1]{fontenc}
\usepackage[utf8]{inputenc}
\usepackage{microtype}

\usepackage{amsmath,mathtools}
\usepackage{booktabs,array,tabularx,multirow}
\usepackage{graphicx}
\usepackage{xcolor}
\usepackage{xspace}
\usepackage{enumitem}
\usepackage{capt-of} 
\usepackage{needspace} 
\usepackage{float} 
\usepackage{tikz}
\usetikzlibrary{arrows.meta,calc,fit,positioning}

\definecolor{loopblue}{RGB}{35,112,180}
\definecolor{loopgreen}{RGB}{47,133,90}
\definecolor{loopviolet}{RGB}{105,72,170}
\definecolor{loopamber}{RGB}{177,118,16}
\definecolor{loopred}{RGB}{165,28,48}
\definecolor{loopgray}{RGB}{72,86,100}

\newcommand{\base}{\textsc{S2E-Base}\xspace}
\newcommand{\method}{\textsc{S2E-Search}\xspace}
\newcommand{\R}{\mathbb{R}}

\newcommand{\F}{\mathcal{F}}
\newcommand{\Hset}{\mathcal{H}}
\newcommand{\Oset}{\mathcal{O}}

\newcolumntype{L}[1]{>{\raggedright\arraybackslash}p{#1}}
\renewcommand{\arraystretch}{1.12}
\setlist[itemize]{leftmargin=1.4em,itemsep=1pt,topsep=2pt}

\setcopyright{none}

\begin{document}

\title[Separating Configuration from Adaptation]{Separating Configuration
from Adaptation: Verifiable Semantic-to-Executable Search for  Financial Web
Agents}


\author{Chenxi Wang}
\affiliation{%
  \institution{Tsinghua University}
  \country{China}
}

\author{Ye Tao}
\affiliation{%
  \institution{Tsinghua University}
  \country{China}
}

\author{Juncheng Su}
\affiliation{%
  \institution{Tsinghua University}
  \country{China}
}

\author{Guojun Xiong}
\affiliation{%
  \institution{Shanghai Jiao Tong University}
  \country{China}
}

\author{Yan Liu}
\affiliation{%
  \institution{Tsinghua University}
  \country{China}
}
\authornote{Corresponding author.}


\renewcommand{\shortauthors}{Chenxi Wang et al.}

\begin{abstract}
Financial Web agents translate timestamped disclosures into empirical tests, but valid execution requires more than a plausible hypothesis: inputs must be available at decision time, expressions must satisfy temporal and schema constraints, and conclusions must follow from reproducible evaluation. We introduce \textsc{S2E-Search}, a semantic-to-executable environment that separates semantic, search, executable, and empirical authority. Large language models (LLMs) propose source-grounded mechanisms, a period-typed compiler and point-in-time verifier enforce execution constraints, and an offline controller allocates search across hypothesis selection, symbolic-search inputs, and operator families. Publication-time reconstruction reveals that 30.3\% of registered raw-field observations are unavailable at the decision cutoff, highlighting the importance of enforcing temporal validity. Under a fixed search budget, a schedule selected on development tasks transfers to a new task cohort, improving the research-time quality metric by approximately 82\% relative to the default workflow. The tested state-dependent policies do not reliably improve upon the tuned fixed workflow, despite variation in hindsight-optimal search paths. Together, these results establish a verifiable testbed and an evaluation protocol for distinguishing transferable configuration gains from adaptive search gains.
\end{abstract}






\begingroup
\emergencystretch=1em
\maketitle
\endgroup

\section{Introduction}
\label{sec:introduction}

Financial research increasingly relies on information published on the Web.
Periodic reports, exchange announcements, and regulatory filings describe
business activity through documents released at different times and sometimes
revised after publication. Large language model (LLM) agents can read these
disclosures and propose economic hypotheses; for example, that firms whose
operating cash flow diverges from reported earnings subsequently underperform.
Turning such a hypothesis into evidence, however, requires an executable
measurement with explicit fields, accounting periods, investment universes,
and prediction targets. Every input must also have been publicly available
when the historical decision would have been made. A factor that uses a
reported figure before its publication date can appear predictive because of
look-ahead leakage rather than an economic mechanism.

This creates a \emph{semantic-to-executable gap}. Web disclosures express business
events and accounting relationships in language, whereas empirical tests
require precise expressions, valid temporal operations, and a reproducible
evaluation contract. A fiscal report period identifies when business activity
occurred; it does not establish when the corresponding information became
available. Direct code generation can obscure this distinction, along with
choices about fields, dependencies, and revisions. A reliable financial Web
agent therefore needs an explicit interface that preserves source provenance
and determines whether a proposed measurement is admissible before its
predictive performance is assessed.

Validity alone does not resolve how research effort should be allocated.
Point-in-time (PIT) reconstruction, candidate evaluation, and symbolic search
consume model calls and compute, while many plausible hypotheses fail only
after some of this cost has been incurred. Under a fixed budget, the agent
must decide which hypotheses to verify, which verified inputs to compose,
and which operator families to explore. These choices raise a second,
distinct question: \emph{does decision-time state help the agent allocate
search more effectively than a well-configured fixed workflow?}
An improvement over a default pipeline may reflect a better global
configuration without demonstrating that the agent has learned when to adapt.

We introduce \method, an authority-separated environment for
\emph{budgeted semantic-to-executable search}. An LLM holds semantic
authority and proposes mechanisms grounded in disclosure spans; a controller
holds search authority over registered allocation choices; a period-typed
compiler holds executable authority; and deterministic PIT evaluators hold
empirical authority under a frozen contract. Neither the LLM nor the
controller can override validity constraints or substitute confidence for
measured evidence, and every artifact, outcome, failure, and cost is
recorded for replay.

This separation lets us distinguish configuration gains from adaptive gains.
Following the virtual-best versus single-best distinction in algorithm
selection, we define an \emph{adaptivity gap}: a hindsight Oracle may choose
a different path for each task, but a policy earns adaptive credit only for
the part of that opportunity it can reach from decision-time information. We
therefore compare state-dependent policies with tuned fixed workflows on
matched tasks.

Our implementation makes three fixed-order decisions, each with three
registered alternatives: which semantic hypotheses enter PIT verification,
which verified inputs become genetic-programming (GP) terminals, and which
GP operator families receive compute. We execute all 27 paths on 60 task
banks (1,620 trajectories) with fixed budget and stage order; the controller
is trained offline and does not learn verification timing, stopping, or
budgets. Publication-time reconstruction finds that 30.3\% of registered
raw-field observations are unavailable at the decision cutoff. Under this
constraint, a fixed schedule selected on development tasks improves
research-time factor quality by about 82\% over the default workflow on a
new cohort and replicates on two later cohorts, whereas the tested
state-dependent policies do not reliably improve on it. Variation in
hindsight-optimal paths alone is therefore not evidence of adaptive value.

\noindent\textbf{Our contributions are summarized as follows.}

\noindent    $\triangleright$ \textbf{Financial Web research as a verifiable agent problem.} We formulate source-grounded hypothesis testing under publication-time
availability and implement \method to connect semantic proposals with
period-typed execution and deterministic PIT evaluation, while preserving
distinct semantic, search, executable, and empirical authority.\\
    $\triangleright$ \textbf{A protocol for identifying adaptive search value.}
We formalize the distinction between hindsight path heterogeneity and
gains accessible from decision-time information, and evaluate adaptive
policies against tuned fixed workflows under matched conditions.\\
    $\triangleright$ \textbf{Evidence for transferable configuration gains.}
A complete-factorial study quantifies the consequences of publication-time
alignment and demonstrates that a tuned fixed schedule transfers across
task cohorts. Comparisons with state-dependent controllers establish an
empirical reference for separating workflow improvements from gains
attributable to adaptation.

\section{Related Work}
\label{sec:related}

\paragraph{Web and tool-using research agents.}
Web agents combine retrieval, reasoning, and external actions. WebGPT and ReAct
show how language models can browse or interleave reasoning with tool use
\citep{nakano2021webgpt,yao2023react}. Their outputs are commonly evaluated at
the answer or trajectory level. Financial Web research imposes a different
contract: a claim grounded in an online disclosure must retain its source span
and publication time, compile into a typed measurement, and be judged only by
a registered PIT test. Provenance and temporal availability are therefore part
of correctness rather than optional metadata.

\paragraph{Executable scientific and financial discovery.}
Research agents increasingly generate hypotheses, code, experiments, and
reports. The AI Scientist and ScienceAgentBench connect language-guided research
to executable programs and measured costs
\citep{lu2024aiscientist,chen2025scienceagentbench}; symbolic regression connects
free-form ideas to explicit mathematical objects
\citep{schmidt2009distilling}. In finance, classical factor research tests economically motivated variables,
while genetic programming searches explicit operator compositions
\citep{fama1992cross,fama1993common,koza1992genetic,cui2021alphaevolve}.
Recent LLM systems propose interpretable factors or coordinate iterative
quantitative research
\citep{li2024neurosymbolic,kou2024autostrategy,tang2025alphaagent,li2025rdagent,liu2026cogalpha}.
\method\ treats both families as modules rather than competitors: an LLM
proposer holds semantic authority and a GP engine executes search, both
behind the same compiler and verifier, and the GP-only and LLM-only arms of
Section~\ref{sec:rq4} stand in for them. Our focus is therefore not whether
one more factor can be found, but the control layer between source-grounded
mechanisms and an auditable PIT evaluator: whether verification allocation
has value and whether that value is identifiable from decision-time state.
\label{sec:related-finance}

\paragraph{Budgeted control and algorithm selection.}
Meta-reasoning treats computation as an action whose value must justify its
cost \citep{russell1991right}. RL provides abstractions for sequential and
hierarchical decisions \citep{sutton1999between,sutton2018reinforcement}, and
recent work applies RL to LLM-agent planning and tool trajectories
\citep{li2025rltr,luo2025agentlightning}. Closest to our evaluation question,
algorithm selection distinguishes a virtual best solver (the hindsight-best
choice per instance) from a single best solver (the strongest fixed choice)
\citep{rice1976algorithm,xu2008satzilla,bischl2016aslib}. We adapt this distinction
to research-agent control: task heterogeneity visible to a hindsight Oracle is
not adaptive value unless decision-time state predicts a gain over the tuned
fixed schedule.

\begin{figure*}
    \centering
    \includegraphics[width=0.995\linewidth]{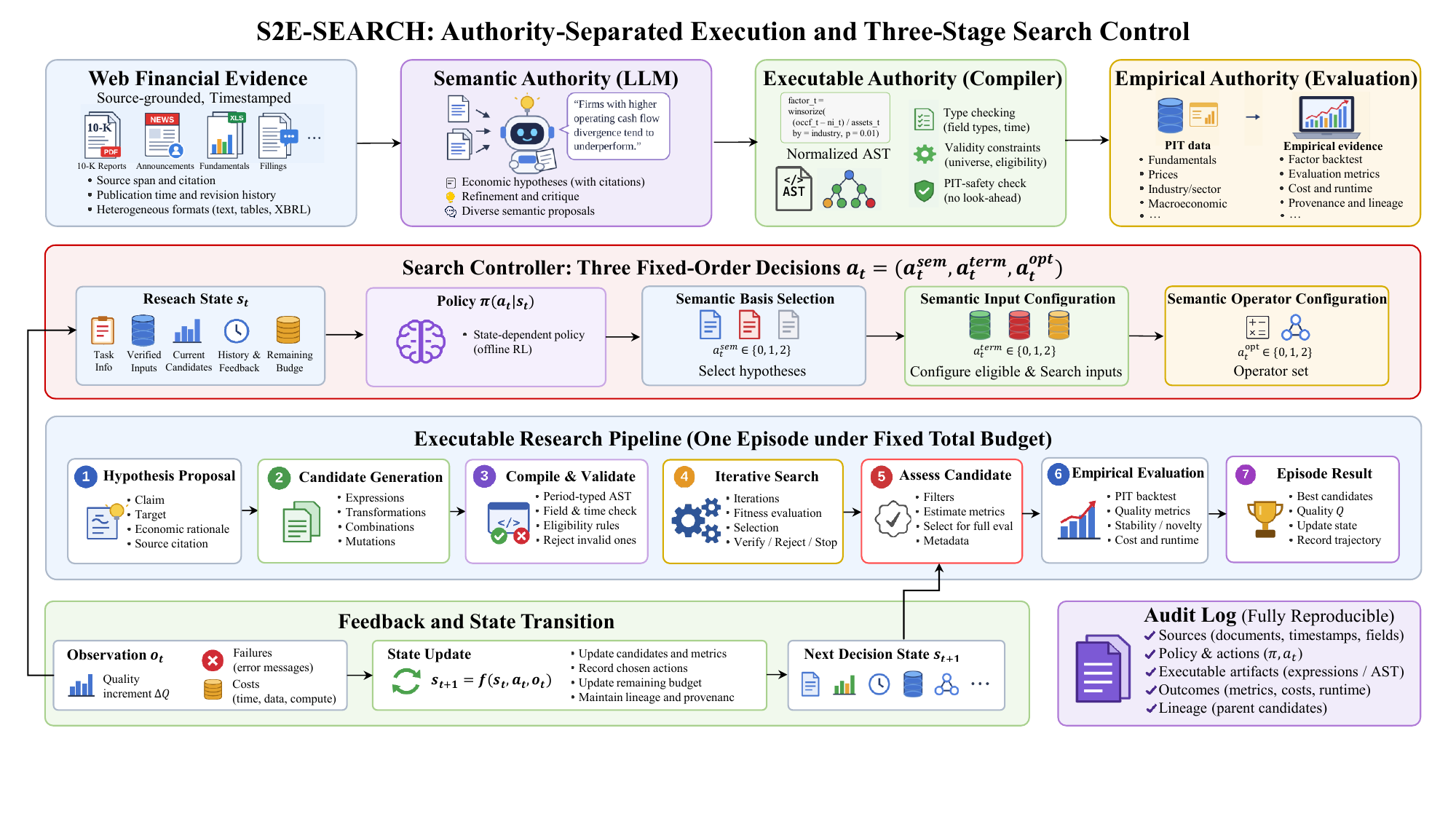}
    \vspace{-1cm}
    \caption{Framework overview and implemented control interface.
The upper row assigns semantic, executable, and empirical authority to
separate components: an LLM proposes source-grounded hypotheses, a
period-typed compiler decides executability, and a deterministic PIT
verifier decides empirical support. The controller row holds search
authority only; it selects semantic bases, GP terminals, and GP operator
families. These three fixed-order decisions define 27 registered paths
under a fixed GP budget; verification timing, stopping, stage order,
and budget size are not learned.}
    \label{fig}
\end{figure*}

\section{Problem Formulation: Verifiable Financial Web Research}
\label{sec:base}
We formulate financial Web research as constrained search over registered
research paths: a source-grounded hypothesis must become a temporally
admissible executable measurement before deterministic evaluation can assign
it empirical support. Figure~\ref{fig} shows the authority boundaries and the
three-stage control interface of \method.

\subsection{Task Definition and Publication-Time Availability}

\paragraph{Evidence and availability.}
Let \(\mathcal W\) be a registry of Web-published financial disclosures.
Each evidence item \(e\in\mathcal W\) reports a value for a key \(k_e\)
(firm, field, and report period \(p_e\)) and carries a Web publication time
\(u_e\), a source identifier and span, and a revision identifier. A revision
of an earlier value is recorded as a new item with the same key and a later
publication time. At financial decision time \(\tau\), the admissible
evidence is
\begin{equation}
 \mathcal W_{\leq\tau}=\{e\in\mathcal W:\ u_e+\ell\leq\tau\},
 \label{eq:web-availability}
\end{equation}
where \(\ell\geq 0\) is a fixed availability lag applied after publication.
When several admissible items share a key, the registry reads the most
recently published one,
\(e^{\star}_{\tau}(k)=\arg\max\{u_e: e\in\mathcal W_{\leq\tau},\ k_e=k\}\);
a revision published after \(\tau-\ell\) therefore cannot alter a decision
at \(\tau\). The report period states when the business activity occurred;
only the publication time determines when its value may enter a
measurement. A compiled factor is admissible at \(\tau\) only if every value
it reads comes from \(\mathcal W_{\leq\tau}\).

\paragraph{From hypotheses to evidence cards.}
At research step \(t\), a semantic hypothesis \(h\in\Hset_t\) records an
economic claim, a stable identity, supporting disclosure spans, and parent
lineage. It states what may be true; it does not define a measurement. To
test \(h\), the agent pairs it with a registered measurement schema
\(\omega\in\Omega\), which fixes the target, the universe, and the admissible
field and period types, and calls the compiler
\begin{equation}
 \Gamma(h,\omega,\mathcal W_{\leq\tau})\;\rightarrow\; g\in\mathcal G
 \quad\text{or}\quad \phi\in\Phi,
 \label{eq:compiler-contract}
\end{equation}
where \(\mathcal G\) is a period-typed factor language and \(\Phi\) is a
registry of field, grammar, period, dependency, and availability failures.
The compiler returns either a valid artifact or a typed failure; it never
repairs an expression silently. A deterministic verifier executes a valid
artifact under a frozen evaluation contract \(\kappa\) and returns an
evidence card
\begin{equation}
 \epsilon(g)=\mathcal V(g;\mathcal W_{\leq\tau},\kappa)
  =(y,v,c,\eta,\phi),
 \label{eq:evidence-card}
\end{equation}
where \(y\) is the measured outcome, \(v\) the verifier's validity flag,
\(c\) the realized cost, \(\eta\) the disclosure provenance and artifact
lineage, and \(\phi\) an optional failure code. Only evidence cards, never a
model's confidence, may update empirical state.

\paragraph{Research objective.}
A research path \(a\in\mathcal A\) is a registered sequence of allocation
decisions: which hypotheses enter verification and how search effort is
spent on them. Every path in \(\mathcal A\) is registered with a budget no
larger than \(B_{\max}\). For a task with initial state \(s\), executing
\(a\) yields a set of evidence cards \(\mathcal E_s(a)\). We score it by a
utility \(U\) that reads evidence cards only, and define the path quality
\begin{equation}
 q(s,a)=\mathbb E\big[\,U(\mathcal E_s(a))\,\big],
 \qquad
 a^{\star}(s)\in\arg\max_{a\in\mathcal A} q(s,a),
 \label{eq:objective}
\end{equation}
where the expectation is over execution randomness such as LLM sampling and
GP seeds. The goal is a high-utility set of validated hypotheses, not the
largest set of plausible statements. In \method, \(\mathcal A\) contains
\(3^3=27\) paths with the same total GP budget, and \(U\) is the
research-time quality \(Q\) of Section~\ref{sec:policy}. The hindsight-best
path \(a^{\star}(s)\) is generally not computable before execution;
Section~\ref{sec:adaptivity-gap} asks how much of it can be reached from
decision-time information.

\subsection{Why the Problem Is Difficult}
Financial Web research imposes five constraints. Inputs must respect
publication times and revision histories
(Equation~\eqref{eq:web-availability}), while semantic hypotheses require
explicit, type-checked measurements
(Equation~\eqref{eq:compiler-contract}). Unequal verification costs and
delayed failures require sequential budget allocation. Proposal and search
authority must remain separate from executable and empirical authority
(Section~\ref{sec:substrate-contract}). Finally, hindsight-optimal paths
may vary without being predictable from decision-time information, motivating
the adaptivity analysis in Section~\ref{sec:adaptivity-gap}.

\subsection{Financial Interface and Audit Contract}
\label{sec:substrate-contract}
Table~\ref{tab:interface-contract} instantiates the formulation as a frozen
evidence registry and six interfaces, each with a minimum contract, its
registered implementation, and the single authority allowed to produce its
output. A component may read other authorities' outputs but never write
them; the environment writes a replay record that binds all outputs through
hashes, seeds, and tool versions.

\begin{table*}[t]
\centering
\small
\setlength{\tabcolsep}{4pt}
\renewcommand{\arraystretch}{1.08}
\caption{{Authority-separated contract and its registered implementation.
Each output may be produced only by the authority in the last column (the
environment writes the replay record); other components may only read it.
Corpus size and source-span coverage were not reported.}}
\begin{tabularx}{\textwidth}{@{}L{0.10\textwidth}L{0.35\textwidth}>{\raggedright\arraybackslash}XL{0.095\textwidth}@{}}
\toprule
\textbf{Interface} & \textbf{Minimum contract} & \textbf{Registered implementation in \method} & \textbf{Authority} \\
\midrule
Web evidence registry & Disclosure value keyed by firm, field, and report
period; Web publication time; source identifier and span; revision
identifier & Timestamped publication records with source-input hash and
parsed-field provenance; 229 PIT-reconstructed fields (69 stock, 80
trailing-four-quarter, 80 single-quarter flows); frozen in all experiments
& Frozen input \\
Proposal schema & Economic claim; disclosure IDs and source spans; report and
publication times; parent lineage; requested measurement & Frozen language
modules instantiate bounded content for each registered semantic-basis
alternative; responses cached for replay & Semantic \\
Controller action & One registered alternative ID per stage, drawn from the
legal mask; no edits to hypotheses, artifacts, or scores & Three
fixed-order decisions with three alternatives each (27 paths per bank);
60 factorial banks, 1,620 executed paths (Table~\ref{tab:cohorts}) & Search \\
Compiler & Normalized, versioned accounting AST; registered field IDs; period
types; availability check against \(\mathcal W_{\leq\tau}\); typed failure
instead of silent repair & Period-typed accounting AST over registered
fields (Table~\ref{tab:periods}) or a registered failure in \(\Phi\)
& Executable \\
Verifier & Immutable PIT snapshot; registered universe, eligibility mask,
signal lag, return target, and neutralized rank evaluation & PIT
materialization; frozen universe and mask; one-day signal lag; five-day
forward-return label; industry- and size-neutralized RankIC & Empirical \\
Evidence card & Outcome, validity, realized cost, disclosure provenance,
artifact lineage, contract version, hashes, and failure codes & Card
\((y,v,c,\eta,\phi)\) of Equation~\eqref{eq:evidence-card}, written only by
the verifier & Empirical \\
Replay record & Policy and state hashes; three allocation choices; artifact and
source-input hashes; seeds, tool versions, and realized transition & Nine
strict-PIT executions rebuilt from timestamped publication records; 162/162
exact replay comparisons accepted & Audit \\
\bottomrule
\end{tabularx}
\label{tab:interface-contract}
\end{table*}

The compiler is the most finance-specific interface. Balance-sheet items are
stocks observed at a date, whereas income and cash-flow items are flows over
a period, often reported cumulatively within a fiscal year. The compiler
assigns every input a type from Table~\ref{tab:periods} and admits only
type-compatible compositions. For the running hypothesis of
Figure~\ref{fig},
\((\mathrm{TTM}(\mathit{occf},\tau)-\mathrm{TTM}(\mathit{ni},\tau))
/\mathrm{Stock}(\mathit{assets},\tau)\) compiles, whereas subtracting a
quarterly flow from a trailing flow returns a typed failure, before any
predictive score is visible.

\begin{table}[t]
\centering
\footnotesize
\setlength{\tabcolsep}{3pt}
\caption{Period types enforced by the compiler. A composition across
incompatible types returns a typed failure in \(\Phi\).}
\begin{tabularx}{\columnwidth}{@{}L{0.23\columnwidth}L{0.27\columnwidth}X@{}}
\toprule
\textbf{Category} & \textbf{Representation} & \textbf{Enforced interpretation} \\
\midrule
Stock & \(\mathrm{Stock}(\tau)\) & Value available at decision time \(\tau\). \\
Cumulative flow & raw field & Cannot enter an expression directly. \\
Quarterly flow & \(\mathrm{QTR}(v,\tau)\) & Value attributed to one fiscal quarter. \\
Trailing flow & \(\mathrm{TTM}(v,\tau)\) & Trailing four-quarter construction. \\
Rolling transform & \(\mathrm{Roll}_K(z,\tau)\) & Past-only window with literal \(K>0\). \\
\bottomrule
\end{tabularx}
\label{tab:periods}
\vspace{-0.5cm}
\end{table}

\subsection{Adaptivity Gap as Algorithm Selection}
\label{sec:adaptivity-gap}
Equation~\eqref{eq:objective} defines the best path in hindsight; a
deployable agent must choose from information available at decision time.
Algorithm selection draws the same line between the virtual best solver
(VBS), chosen per instance after all outcomes are known, and the single best
solver (SBS), the strongest fixed choice across instances
\citep{rice1976algorithm,xu2008satzilla,bischl2016aslib}.
 
Let \(a^{\mathrm{def}}\in\mathcal A\) be the untuned default workflow, and
let \(\mathcal I=(\mathcal I_0,\mathcal I_1,\ldots)\) be decision-time
information: \(\mathcal I_t\) contains the task description and registered
summaries of earlier stages, but no later outcome and no evaluation-period
return. A policy \(\pi\in\Pi(\mathcal I)\) chooses its stage-\(t\) decision
from \(\mathcal I_t\); write \(q(s,\pi)\) for the expected utility of the
path it generates and \(V(\pi)=\mathbb E_s[q(s,\pi)]\). The reference values
are
\begin{align}
 V_{\mathrm{def}} &= \mathbb E_s\!\left[q(s,a^{\mathrm{def}})\right],\quad
 V_{\mathrm{fixed}} = \max_{a\in\mathcal A} \mathbb E_s[q(s,a)],\\
 V_{\mathcal I} &= \sup_{\pi\in\Pi(\mathcal I)} V(\pi),\quad
 V_{\mathrm{oracle}} = \mathbb E_s\!\left[\max_{a\in\mathcal A} q(s,a)\right].
\end{align}
Best-Fixed is the SBS analogue and Oracle the VBS analogue. Every constant
path belongs to \(\Pi(\mathcal I)\), and no policy can exceed per-task
hindsight, so
\(V_{\mathrm{def}}\leq V_{\mathrm{fixed}}\leq V_{\mathcal I}\leq V_{\mathrm{oracle}}\).
The hindsight Oracle gap therefore decomposes into two nonnegative parts,
\begin{equation}
\underbrace{V_{\mathrm{oracle}}-V_{\mathrm{fixed}}}_{G_{\mathrm{oracle}}}
=
\underbrace{V_{\mathcal I}-V_{\mathrm{fixed}}}_{G_{\mathrm{ident}}}
+
\underbrace{V_{\mathrm{oracle}}-V_{\mathcal I}}_{G_{\mathrm{resid}}},
\label{eq:adaptivity-gap}
\end{equation}
and the total gain over the default is
\(V_{\mathrm{oracle}}-V_{\mathrm{def}}=G_{\mathrm{conf}}+G_{\mathrm{oracle}}\)
with configuration gain \(G_{\mathrm{conf}}=V_{\mathrm{fixed}}-V_{\mathrm{def}}\).
 
\(G_{\mathrm{conf}}\) is configuration value, which a single fixed path
obtains without any state; \(G_{\mathrm{oracle}}\) measures realized task
heterogeneity; and only \(G_{\mathrm{ident}}\) is adaptive value, the part of
that heterogeneity a policy can exploit from \(\mathcal I\). Because
\(V(\pi)-V_{\mathrm{def}}=G_{\mathrm{conf}}+(V(\pi)-V_{\mathrm{fixed}})\), a
gain over Default may consist entirely of configuration value. An adaptive
claim requires \(V(\pi)>V_{\mathrm{fixed}}\) on matched held-out tasks using
only \(\mathcal I\).
 
\paragraph{Estimation.}
All values are estimated on finite task banks with one execution per path,
which biases two of them. A fixed path chosen on the evaluated banks
overstates \(V_{\mathrm{fixed}}\), so Best-Fixed is selected without the
evaluated bank and Tuned-Fixed on a separate cohort (C1 in
Table~\ref{tab:cohorts}). The empirical Oracle takes a maximum over noisy
single executions and is biased upward: \(\widehat G_{\mathrm{oracle}}\)
contains execution noise as well as exploitable heterogeneity and is best
read as an upper bound on the latter.

\section{Method: Authority-Separated Verification Allocation}
\label{sec:method}

\subsection{Why a Separate Search Controller?}
\label{sec:controller}
The compiler and verifier decide whether a factor is legal and what its
evaluation supports, not where limited research effort should go. \method\
assigns that choice to a controller with search authority only
(Table~\ref{tab:interface-contract}): it may allocate budget poorly, but it
cannot create a field, edit a score, or override an availability rule.
Because changing the controller changes only which registered operations
run, differences in measured quality are attributable to allocation, and the
same choices can be made by a constant path, a state-dependent policy, or a
hindsight Oracle, as Section~\ref{sec:adaptivity-gap} requires.

\subsection{The Controlled Discovery Pipeline}
\label{sec:pipeline}
\label{sec:substrate}
\label{sec:finance-instantiation}
The controller allocates effort within a fixed discovery pipeline. We
describe its financial instance; another domain would replace the factor
language and the verifier while keeping the interfaces of
Table~\ref{tab:interface-contract}. The disclosure registry is frozen in all
experiments, so the study evaluates research over Web evidence but not
adaptive browsing or retrieval.

\paragraph{Factors.}
At financial time \(\tau\), let \(\mathcal N_\tau\) be the security
universe, \(m_{i,\tau}\) the eligibility mask, and \(R_{i,\tau+1}\) the
future-return target of security \(i\). A compiled hypothesis is a factor
\begin{equation}
 f:\ \mathcal W_{\leq\tau}\longmapsto x^{(f)}_{\tau}\in
 \R^{|\mathcal N_\tau|}.
 \label{eq:factor-map}
\end{equation}
Its inputs retain both report periods and Web publication times. The
compiler enforces Equation~\eqref{eq:web-availability} and the period types
in Table~\ref{tab:periods}; an unavailable field or an incompatible
expression becomes a typed failure. Compiled candidates are screened by the
magnitude of their mean quarterly IC and filtered for redundancy by mean
absolute Spearman correlation (Appendix~\ref{app:controller-protocol}). The
screening magnitude only fixes each candidate's direction; the controller's
quality \(Q\) (Section~\ref{sec:policy}) uses signed, industry- and
size-neutralized RankIC, so selection direction and reward cannot disagree.

\paragraph{Symbolic search.}
After redundancy filtering, genetic programming (GP) composes registered
accounting primitives \(\F_{\mathrm B}\), retained semantic factors
\(\F_{\mathrm S}\), and allowlisted operators \(\Oset\) into expressions of
the period-typed language,
\begin{equation}
 e\in\mathcal G(\F_{\mathrm B}\cup\F_{\mathrm S},\Oset)\subseteq\mathcal G.
 \label{eq:gp-space}
\end{equation}
A frozen semantic critic sees only the expression and returns
\(L(e)\in[0,10]\). With numerical score \(\psi(e)\), base fitness is
\begin{equation}
 \operatorname{Fit}(e)=\psi(e)-\lambda\left(1-\frac{L(e)}{10}\right).
 \label{eq:base-fitness}
\end{equation}
The critic may reorder candidates during search, but it cannot admit them:
a candidate is admitted only after fresh execution by the verifier passes a
deterministic gate. This keeps the critic inside search authority and out of
empirical authority. We call this pipeline in its original configuration
\base{}.

\subsection{Implemented Three-Decision Process}
\label{sec:decisions}
The controller configures the pipeline through three allocation decisions
per task, made in a fixed order. At stage \(t=0\) it selects the
\emph{semantic basis}, which determines the hypotheses that are compiled,
screened, and retained in \(\F_{\mathrm S}\). At \(t=1\) it selects the
\emph{GP terminals}: 24 primitives in \(\F_{\mathrm B}\) from a registered
30-field bank (the original, activity-based, or diversity-based selection),
which six retained semantic factors then join. At \(t=2\) it selects the
\emph{GP operators}, which fix the allowlisted family \(\Oset\) that
receives search compute.
Each stage has three registered alternatives, so the path set of
Section~\ref{sec:base} is
\begin{equation}
 a=(a_0,a_1,a_2)=(a^{\mathrm{sem}},a^{\mathrm{term}},a^{\mathrm{opt}})
 \in\mathcal A=\{0,1,2\}^{3}.
 \label{eq:action}
\end{equation}
We write a path as a three-digit code in this order. The original workflow is
\(a^{\mathrm{def}}=000\), and the fixed path selected on cohort C1 is \(211\)
(Table~\ref{tab:path-code-map}). All \(3^3=27\) paths are executed in the
factorial cohorts C1 and C2 (Table~\ref{tab:cohorts}). Every path then runs
GP under the same budget of 480 evaluations per episode: the decisions change
where verification and search effort is spent, not how much is spent.

\paragraph{State and observation.}
At stage \(t\in\{0,1,2\}\), the registered state is
\begin{equation}
 s_t=(\mathcal W,\Hset_t,F_t,P_t,E_t,B_t),
 \label{eq:state}
\end{equation}
where \(\mathcal W\) is the frozen disclosure registry, identified by hash;
\(\Hset_t\) holds semantic candidates and their coverage; \(F_t\) stores
compiled factors; \(P_t\) records the pending GP inputs or population;
\(E_t\) stores evidence cards, typed failures, redundancy, quality, and
lineage; and \(B_t\) records the stage index and logged resource use. The
controller does not read \(s_t\) directly. It observes a pre-decision
summary \(o_t=O(s_t)\): semantic coverage, factor-quality distributions,
field groups, expression features, typed failures, and prior-stage outcomes.
This summary is the decision-time information \(\mathcal I_t\) of
Section~\ref{sec:adaptivity-gap}; raw future-return panels never enter it.

\paragraph{Transitions and masks.}
A legal decision produces a typed transition
\begin{equation}
 (s_t,a_t)\xrightarrow{\ \text{execute stage } t\ }
 (\epsilon_t,c_t,s_{t+1}),
 \label{eq:transition}
\end{equation}
where \(\epsilon_t\) is an evidence card or typed failure
(Equation~\eqref{eq:evidence-card}) and \(c_t\) is the realized model and
compute cost. Deterministic masks define the legal set
\(\mathcal A_t(s_t)\subseteq\{0,1,2\}\), removing any choice that violates
the stage order, field registry, period types, or source-availability
contract.

\subsection{Policy Learning and Comparator Design}
\label{sec:policy}
\paragraph{Learning signal.}
The research-time quality \(Q(s_t)\) is the mean of the best three signed,
industry- and size-neutralized 2022 RankIC values among evaluable candidates
in \(s_t\). The stagewise reward is its increment,
\begin{equation}
 r_t=Q(s_{t+1})-Q(s_t),\qquad
 \sum_{t=0}^{2}r_t=Q(s_3)-Q(s_0),
 \label{eq:reward}
\end{equation}
so \(U(\mathcal E_s(a))=Q(s_3)\) in Equation~\eqref{eq:objective}, and
\(Q(s_0)\) cancels in every paired contrast. Costs and failures are logged
but not penalized. The reward is delayed: the terminal decision changes the
GP input without creating an evaluable factor, so its immediate increment is
zero (Appendix~\ref{app:rl-action-pilot}), and the controller must estimate
continuation quality.
 
\paragraph{Policy class.}
This is an offline policy-learning and algorithm-selection study, not a new
RL algorithm. A policy selects a registered alternative by estimated
continuation quality,
\begin{equation}
 a_t=\pi_\theta(o_t)
 =\arg\max_{a\in\mathcal A_t(s_t)}\widehat q_\theta(o_t,a),
 \label{eq:policy}
\end{equation}
where \(\widehat q_\theta(o_t,a)\) estimates expected terminal quality after
choosing \(a\) and following the policy thereafter. The family includes
ridge fitted-Q iteration (Ridge-FQI), expectile regression, conservative
pairwise ranking, two-vote consensus, advantage-weighted MLPs, and
state-ablated variants (Appendix~\ref{app:rl-architecture}). Factorial
execution on C1 and C2 reveals all 27 outcomes per bank as counterfactual
training targets, and folds are grouped by bank so that no held-out path
enters its own fit.
 
\paragraph{Comparators.}
\emph{Default} runs path 000 and estimates \(V_{\mathrm{def}}\).
\emph{Tuned-Fixed} runs path 211, selected on C1 and frozen, and estimates
\(V_{\mathrm{fixed}}\) on C2--C4. \emph{Best-Fixed} runs the path with the
highest mean \(Q\) on the other banks of the same cohort and estimates
\(V_{\mathrm{fixed}}\) within it. A \emph{state policy} estimates
\(V(\pi)\). The \emph{Oracle} takes the best of the 27 realized paths per
bank; it estimates \(V_{\mathrm{oracle}}\) with upward bias and is never
deployable. An adaptive contrast is a state policy minus Best-Fixed or
Tuned-Fixed, never minus Default.
\subsection{Authority-Separated Execution and Replay}
\label{sec:replay}
At each stage the policy emits only an alternative ID; frozen language
modules, the compiler, PIT tools, and the verifier then produce the semantic
content, artifact, admissible data, and evidence card. The environment writes
the replay record of Table~\ref{tab:interface-contract} and accepts a
trajectory only if it passes the mask checks, preserves PIT provenance,
yields finite \(Q\) at all four states, satisfies
Equation~\eqref{eq:reward}, and replays its execution chain
(Appendix~\ref{app:controller-protocol}). The empirical claim is
deliberately narrow: \method\ tests whether decision-time state improves
\emph{allocation among three implemented choices} over a tuned fixed
schedule, not learned \textsc{Verify}, \textsc{Stop}, variable budgets, or
adaptive Web retrieval.

\section{Experiments}
\label{sec:experiments}
\label{sec:results}

\subsection{Questions and Protocol}
\label{sec:protocol}
\label{sec:questions}
We aim to answer four key questions in the order of the paper's claims.
\textbf{RQ1:} does publication-time availability change research inputs and
measured factor quality?
\textbf{RQ2:} does a tuned fixed configuration transfer to new tasks, and do
state-dependent policies improve on it?
\textbf{RQ3:} how much of the hindsight Oracle gap is identifiable from
decision-time state?
\textbf{RQ4:} does the substrate produce usable executable hypotheses?

\paragraph{Cohorts and periods.}
The controller study uses four bank cohorts in temporal order
(Table~\ref{tab:cohorts}). Path 211 is selected on C1 and frozen; C2 tests its
transfer. C1 and C2 execute all 27 paths per bank and are later pooled for
policy screening, while C3 and C4 test frozen policies prospectively. Four
periods are kept separate: 2017--2021 data select the RQ1 factors, 2022 data
define \(Q\) and the RQ4 selection rule, 2023 is the RQ1 diagnostic year,
and 2024-01-02--2026-05-15 is the previously inspected RQ4 window, so RQ4 is
exploratory. All cohorts run under publication-time alignment
(Equation~\eqref{eq:web-availability}), and inference is paired by bank.
For protocol details, please refer to  Appendices~\ref{app:base-results}
and~\ref{app:rl-pilot}.

\begin{table}[t]
\centering
\footnotesize
\setlength{\tabcolsep}{3pt}
\caption{Controller-study cohorts in temporal order. Banks are valid over
registered; C3 and C4 missed their registered denominators, so their
intervals are descriptive.}
\begin{tabularx}{\columnwidth}{@{}lrlX@{}}
\toprule
Cohort & Banks & Paths per bank & Role and status \\
\midrule
C1 & 30 & all 27 & Selects 211; original adaptivity gate \\
C2 & 30 & all 27 & Prospective transfer of 211; revised gate \\
C1+C2 & 60 & all 27 & Policy and ablation screening; repeatedly inspected \\
C3 & 53/60 & 000, 211, policy & Frozen Ridge-FQI; prospective \\
C4 & 26/30 & 000, 211, policy & Frozen two-vote and pairwise; prospective \\
\bottomrule
\end{tabularx}
\label{tab:cohorts}
\vspace{-1cm}
\end{table}

\subsection{RQ1: Does Publication-Time Availability Matter?}
\label{sec:rq1}
\label{sec:pit-effect}
\begin{figure*}[t]
\centering
\includegraphics[width=0.84\textwidth]
{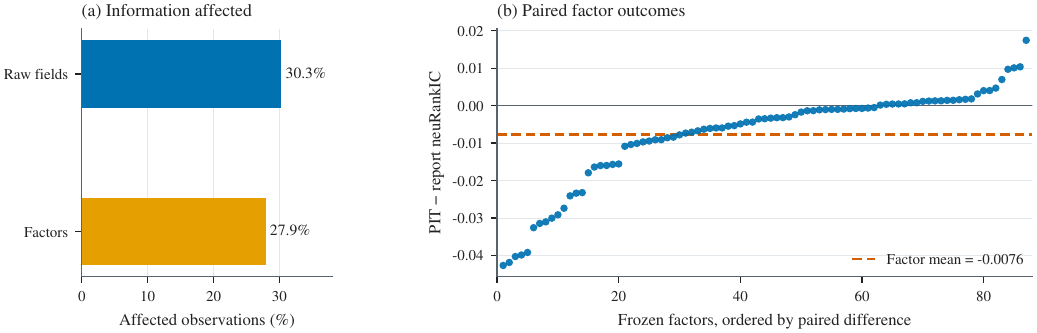}
\caption{PIT alignment changes input availability and measured factor
performance. Left: raw-field unavailability and factor values removed or
changed (different denominators). Right: paired 2023 neutralized RankIC
differences for 87 frozen factors.}
\label{fig:pit-effect}
\end{figure*}

Equation~\eqref{eq:web-availability} changes both what a factor can read
and how good it appears (Figure~\ref{fig:pit-effect}).

\paragraph{Inputs.}
Across 14,903,163 observed registered raw-field--stock--report-quarter values
from 2017Q1 to 2023Q4, 4,515,724 (30.30\%) were unavailable at the decision
cutoff, with a median publication delay of 54.70 days. A pipeline that
aligned values by report period would thus have read nearly one in three raw
values before their publication. The effect propagates to factors: for 87
accepted semantic formulas selected on 2017--2021 discovery data,
report-period alignment yields 1,779,672 finite factor--stock--quarter values
in 2023, of which publication-time alignment removes 466,929 and changes
another 29,922, affecting 27.92\% in total.

\paragraph{Measured quality.}
All 87 factors have 236 evaluable trading days in 2023 under both alignments.
Their mean neutralized RankIC is 0.00486 under publication-time gating and
0.01250 under report-period alignment, a paired factor mean difference of
\(-0.00765\) (publication-time minus report-period; median \(-0.00348\)).
The leaky arm therefore reports about 2.6 times the PIT value. This arm is a
deliberately leaky diagnostic: it uses the same first-published values but
treats them as available from the report date, so the difference isolates
the timing of availability rather than revisions.

\paragraph{Interpretation.}
Because 2023 outcomes were inspected elsewhere in this research, we read
this comparison as descriptive evidence that measured factor quality is
sensitive to information availability, not as an independent confirmatory
estimate. It shows that PIT alignment materially changes research inputs and
measured performance; replicating the performance gap on an untouched
evaluation period remains future work (Section~\ref{sec:limitations}).

\subsection{RQ2: Configuration Value Is Not Adaptive Value}
\label{sec:rq2}
\label{sec:rl-results}
\begin{figure}[t]
  \centering
  \includegraphics[width=0.95\linewidth]{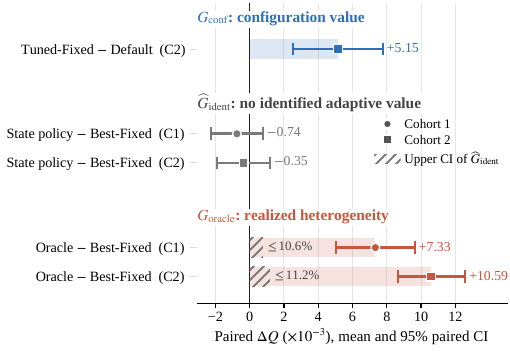}
  \caption{Configuration value is not adaptive value: paired contrasts
  (mean, 95\% CI) for C1 and C2 under Equation~\eqref{eq:adaptivity-gap}.
  Hatched segments mark the positive CI endpoint of
  \(\widehat G_{\mathrm{ident}}\), an optimistic bound on the learnable share
  of \(G_{\mathrm{oracle}}\).}
  \label{fig:separation}
  \label{fig:placeholder}
\end{figure}

Our main result is a separation between configuration and adaptation
(Table~\ref{tab:adaptivity-results}, Figure~\ref{fig:separation}). A tuned
fixed search schedule transfers to every later cohort, but state-dependent
controllers do not reliably improve upon the strongest fixed comparator.

\begin{table*}[t]
\centering
\small
\setlength{\tabcolsep}{4pt}
\caption{Configuration value, adaptive value, and hindsight heterogeneity by
cohort (Table~\ref{tab:cohorts}). Intervals are 95\% paired CIs; \(\dagger\)
marks descriptive 97.5\% intervals on cohorts that missed their registered
valid-pair denominators. Wins, ties, and losses count banks on which the
first arm is better, equal, or worse; n.r.\ means not reported. Oracle uses
outcomes unavailable at decision time.}
\label{tab:adaptivity-results}
\begin{tabular*}{\textwidth}{@{\extracolsep{\fill}}llrlc@{}}
\toprule
Contrast & Cohort & Mean \(\Delta Q\) & Paired interval & Wins / ties / losses \\
\midrule
\multicolumn{5}{@{}l}{\emph{Configuration value} (\(G_{\mathrm{conf}}\))} \\
Tuned-Fixed $-$ Default & C2 & $+0.00515$ & $[+0.00254,+0.00776]$ & 22 / 0 / 8 \\
Tuned-Fixed $-$ Default & C3 & $+0.00418$ & $[+0.00232,+0.00605]^{\dagger}$ & n.r. \\
Tuned-Fixed $-$ Default & C4 & $+0.00368$ & $[+0.00032,+0.00703]^{\dagger}$ & n.r. \\
\midrule
\multicolumn{5}{@{}l}{\emph{Adaptive value} (\(\widehat G_{\mathrm{ident}}\))} \\
State policy $-$ Best-Fixed & C1 & $-0.00074$ & $[-0.00226,+0.00078]$ & 0 / 29 / 1 \\
State policy $-$ Best-Fixed & C2 & $-0.00035$ & $[-0.00188,+0.00119]$ & n.r. \\
Frozen Ridge-FQI $-$ Tuned-Fixed & C3 & $0.00000$ & --- & 0 / 53 / 0 \\
Frozen two-vote, pairwise $-$ Tuned-Fixed & C4 & $-0.00061$ & $[-0.00163,+0.00042]^{\dagger}$ & 0 / 22 / 4 \\
\midrule
\multicolumn{5}{@{}l}{\emph{Hindsight heterogeneity} (\(G_{\mathrm{oracle}}\), not deployable)} \\
Oracle $-$ Best-Fixed & C1 & $+0.00733$ & $[+0.00504,+0.00962]$ & 21 / 9 / 0 \\
Oracle $-$ Best-Fixed & C2 & $+0.01059$ & $[+0.00863,+0.01256]$ & n.r. \\
\bottomrule
\end{tabular*}
\end{table*}

\paragraph{Configuration value transfers.}
Selected on C1 and frozen, Tuned-Fixed (path 211) raises mean \(Q\) from
\(0.00629\) under Default (path 000) to \(0.01143\) on C2, a paired
\(+0.00515\) (95\% CI \([+0.00254,+0.00776]\); 22 wins and 8 losses). This
is an approximately 82\% relative increase on the research-time \(Q\) scale,
not an investment return. C2 passed an amended artifact-portability audit
rather than the original byte-exact cross-server criterion
(Appendix~\ref{app:rl-additional-audit}). The contrast replicates on both
later prospective cohorts, \(+0.00418\) on C3 and \(+0.00368\) on C4, with
descriptive intervals above zero, although neither cohort reached its
registered valid-pair denominator. The gain carries no extra cost: at the
same 480 GP evaluations, 211 uses about 22\% fewer LLM tokens per episode
than 000 on C4 (Table~\ref{tab:rl-cost}).

\paragraph{State-dependent policies do not improve on it.}
State-policy increments over Best-Fixed are negative in C1 and C2
(\(-0.00074\) and \(-0.00035\)), and both intervals include zero; in C1 the
policy departed from the fixed path on only one of 30 banks. Frozen policies
behave the same way prospectively. Ridge-FQI chooses 211 on all 53 valid C3
banks, so its increment over Tuned-Fixed is exactly zero. The two-vote and
conservative-pairwise policies depart on four of 26 valid C4 banks, and each
departure lowers \(Q\); the 26-bank mean is \(-0.000607\)
(Appendix~\ref{app:rl-independent}). The strongest positive evidence is
therefore transferable configuration value, not state-dependent adaptive
value.

\subsection{RQ3: How Much of the Oracle Gap Is Learnable?}
\label{sec:rq3}
\paragraph{Oracle gap.}
Both factorial cohorts show substantial hindsight heterogeneity: Oracle
exceeds Best-Fixed by \(+0.00733\) on C1 and \(+0.01059\) on C2. Yet even an
optimistic calculation using the positive endpoints of the state-policy
intervals closes only \(0.00078/0.00733=10.6\%\) and
\(0.00119/0.01059=11.2\%\) of those gaps (hatched segments in
Figure~\ref{fig:separation}). This is an upper-bound diagnostic, not a policy
estimate: most realized path heterogeneity is not identifiable from the
current decision-time state. Under Equation~\eqref{eq:adaptivity-gap}, the
positive Oracle contrasts estimate \(G_{\mathrm{oracle}}>0\), although part
of this gap may be execution noise rather than heterogeneity
(Section~\ref{sec:adaptivity-gap}). The policy and ablation contrasts provide
no reliable evidence that \(G_{\mathrm{ident}}>0\) under the current state
representation, so superiority to an untuned workflow can be entirely
explained by \(G_{\mathrm{conf}}\).


\paragraph{What decision-time state contributes.}
Full-state conditional-advantage prediction exceeds shuffled-state training
by \(+0.000795\), but the paired interval \([-0.000472,+0.002062]\) includes
zero (\(p=0.214\); Table~\ref{tab:rl-state-ablation}). Contrasts against no
state (\(+0.000406\), \(p=0.641\)) and no factor feedback (\(+0.001071\),
\(p=0.127\)) are also unresolved. Factor feedback is a plausible signal, but
the current data do not identify its adaptive contribution. Because every
path receives the same total GP budget, a budget-state effect is
unidentifiable. Detailed architecture screens remain in
Appendix~\ref{app:rl-architecture}.

\begin{table}[t]
\centering
\footnotesize
\setlength{\tabcolsep}{2.5pt}
\vspace{-0.2cm}
\caption{Exploratory conditional-advantage ablations on the 60 pooled C1+C2
banks, which were repeatedly viewed. Intervals are descriptive after model
selection.}
\begin{tabular}{@{}lrrl@{}}
\toprule
Development state & Switches & $Q-Q_{211}$ & 95\% paired CI \\
\midrule
Full state & 22/60 & $+0.000293$ & $[-.000975,+.001561]$ \\
Shuffled states & 19/60 & $-0.000502$ & $[-.001633,+.000630]$ \\
No state & 12/60 & $-0.000113$ & $[-.001507,+.001281]$ \\
No factor feedback & 13/60 & $-0.000778$ & $[-.001432,-.000124]$ \\
\bottomrule
\end{tabular}
\label{tab:rl-state-ablation}
\vspace{-0.1cm}
\end{table}


\subsection{RQ4: Verifiable-Substrate Sanity Check}
\label{sec:rq4}
The frozen \base{} set (Section~\ref{sec:pipeline}) has the largest
equal-weight ensemble neutralized RankIC, the prespecified primary metric
(Appendix~\ref{app:base-protocol}): 0.00838, versus 0.00002 for GP-only and
0.00405 and 0.00648 for LLM-only without and with descriptions. Its paired
difference from GP-only is \(+0.00836\) (95\% CI \([+0.00123,+0.01550]\),
nominal \(p=0.0214\)), and contrasts with both LLM-only arms include zero;
at the first Holm step the smallest value becomes \(0.064\), so \emph{no
contrast survives Holm correction} \citep{holm1979simple,harvey2016cross}.
The lead is specific to the neutralized metric: on raw Pearson IC and
long--short return, \base{} ranks last of the four arms under all three
combination rules (Tables~\ref{tab:app-rank-full}--\ref{tab:app-lgbm-full}),
possibly because the other arms draw more raw predictive power from the
industry and size exposure that neutralization removes. With the 162/162
strict replays, these results show that the environment produces
nontrivial, reproducible executable hypotheses, not that it dominates other
discovery systems.
\section{Discussion}
\label{sec:discussion}
The central result is not a particular factor formula. An
authority-separated agent can turn timestamped Web disclosures into
replayable PIT tests and expose verification allocation as a measurable
decision problem, and large hindsight variation turns out not to be
sufficient for useful adaptation: a controller must predict the conditional
advantage of departing from a strong fixed action using only decision-time
information. Studies that compare only with an untuned workflow can report an
apparent adaptive gain that is actually a better global configuration, so
tuned fixed comparators, task-matched pairing, and state ablations should be
part of learned-control evaluation. These are claims about verifiable
financial Web research, not evidence of domain-general performance.

\subsection{Limitations and Required Evidence}
\label{sec:limitations}
\emph{Evidence and periods.} The source registry is frozen, so we do not
evaluate browsing, retrieval, revision discovery, or joint allocation
between Web acquisition and verification. The logs do not report corpus size,
source-span coverage, or the full delay distribution. RQ1 uses a previously
inspected year, and configuration value is measured on the research-time
\(Q\) from 2022 selection-period RankIC; whether path 211's factors also
outperform path 000's on an untouched window has not been tested, although
the RQ4 protocol applies directly. RQ4 itself is exploratory: its window was
inspected earlier, the arms search different expression families, no
contrast survives Holm correction, and its secondary endpoints favor other
arms.

\emph{Controller study.} 
The main controller fixes three decisions and a
480-evaluation GP budget; it does not learn stage
order, verification timing, or stopping.
A separate prospective budget diagnostic
(Appendix~\ref{app:variable-budget}) compares fixed
and rule-based stopping, but finds no state-dependent
budget switching or reliable matched-budget gain.
Architectures were screened repeatedly on C1 and C2,
C3 and C4 missed their preregistered denominators,
C2 uses an amended portability audit, and the Oracle
gap may contain execution noise.
Decisive evidence requires a frozen learned controller
evaluated against Default and Tuned-Fixed on untouched
matched tasks. Learned budget adaptation additionally
requires explicit quality--cost optimization,
intermediate \textsc{Verify} decisions, and comparisons
with successive halving or Hyperband.


\emph{Other domains.} The authority separation and adaptivity-gap protocol do
not depend on factor formulas. Scientific literature, product
experimentation, or public-policy data would need their own artifact
language, verifier, utility, and availability constraint.

\subsection{Ethical Considerations}
\label{sec:ethics}
Verifiable research agents can still amplify biased evidence or
inappropriate objectives; provenance and deterministic execution improve
auditability but do not replace human review. Financial prediction is
neither causal evidence nor investment advice, and deployment would require
safeguards for transaction costs, market impact, model risk, access control,
and regulation, as well as retention and access policies for source
documents, prompts, evidence cards, and research logs.

\section{Conclusion}
\label{sec:conclusion}
We formulated financial Web research as budgeted semantic-to-executable
hypothesis search under publication-time availability, with separate
semantic, search, executable, and empirical authority. Enforcing
availability matters: 30.3\% of registered raw-field values are unavailable
at the decision cutoff, and report-period alignment inflates measured
neutralized RankIC about 2.6-fold. A tuned fixed schedule transfers to three
later cohorts, but decision-time state does not identify a reliable increment
over it, and an upper-bound calculation closes only about 11\% of the Oracle
gap. Configuration value and adaptive value are different claims: a
state-dependent agent earns adaptive credit only when it beats a tuned fixed
schedule without using future disclosures or hindsight outcomes.


\bibliographystyle{ACM-Reference-Format}
\bibliography{references}


\appendix
\counterwithin{figure}{section}
\counterwithin{table}{section}

\section{Additional Base-Method Results}
\label{app:base-results}
This appendix reports the complete predictive and portfolio diagnostics for
the base-method comparison in Section~\ref{sec:rq4}. The main text focuses on
neutralized cross-sectional ranking quality; the tables below retain the raw
predictive and downstream portfolio metrics for transparency.

\subsection{Detailed Evaluation Protocol}
\label{app:base-protocol}
Each discovery arm produces 480 unique formulas for each of five seeds, for
2,400 candidates per arm. A common 2022 procedure selects 20 factors and fixes
their directions before the 2024-01-02--2026-05-15 evaluation interval.
Neutralization uses registered industry indicators and log market value with
identical eligibility and missing-value rules. The primary statistic is daily
neutralized Spearman rank correlation; its information ratio is the daily mean
divided by the daily standard deviation without annualization. Raw Pearson IC,
raw RankIC, and long--short portfolio returns are secondary diagnostics.

Common-day differences are evaluated with 20,000 circular moving-block
bootstrap draws and ten-trading-day blocks, which approximately accounts for
serial dependence induced by the overlapping five-day return label. Reported
pairwise \(p\)-values are nominal and unadjusted unless otherwise stated. The
evaluation interval had been inspected during earlier research and is
therefore exploratory rather than an untouched temporal test.

\subsection{Candidate Survival, Factor Quality, and Paired Inference}
\label{app:factor-quality-summary}
\label{app:candidate-survival}
\label{app:paired-inference}
All four discovery methods generate 2,400 candidates across five seeds and use
the same 2022 selection protocol. Table~\ref{tab:main-factor-quality} reports
the number of candidates that pass point-in-time validation and the subsequent
stability screen, which describe the selection pipeline rather than held-out
performance; the individual-factor statistics of the 20 selected factors; and
paired inference on the rank-ensemble daily neutralized RankIC. For the
latter, we construct the date-level difference between \base{} and each
baseline over the 565 common trading days and report 95\% basic bootstrap
intervals with two-sided \(p\)-values computed from the centered bootstrap
distribution under the null of zero mean difference.

The GP-only contrast is nominally below 0.05, but the smallest Holm-adjusted
value is approximately \(0.0214\times3=0.064\); no contrast survives Holm
correction. The point estimates relative to both LLM-only variants are
positive, but their confidence intervals include zero. We therefore do not
infer statistically significant superiority of the fixed \base{} pipeline from
this exploratory comparison.

\begin{table*}[t]
\centering
\apptablestandard
\setlength{\tabcolsep}{3pt}
\caption{Per-arm summary. Each arm generates 2,400 candidates; the stable
rate is relative to PIT-valid candidates. Factor statistics are over the 20
selected factors (higher is better except SD). The last three columns compare
rank-ensemble daily neutralized RankIC over 565 common days; \(p\)-values are
unadjusted. ``Desc.'' denotes field and operator descriptions.}
\begin{tabular*}{\textwidth}{@{\extracolsep{\fill}}lrrrrrrrll@{}}
\toprule
& \multicolumn{2}{c}{2022 selection}
& \multicolumn{4}{c}{Held-out selected factors (neu-RankIC)}
& \multicolumn{3}{c}{\base{} $-$ arm, ensemble} \\
\cmidrule(lr){2-3}\cmidrule(lr){4-7}\cmidrule(l){8-10}
Method & PIT valid & Stable (\%) & Mean & Median & SD & Positive
& Mean $\Delta$ & 95\% CI & $p$ \\
\midrule
\base & 2,349 & 792 (33.7) & \textbf{+0.00314} & +0.00190 & \textbf{0.00614}
& \textbf{13/20} & --- & --- & --- \\
GP-only & 2,358 & 679 (28.8) & +0.00185 & +0.00138 & 0.00734 & 11/20
& $+0.00836$ & $[+0.00123,+0.01550]$ & 0.0214 \\
LLM-only, no desc. & 2,278 & 811 (35.6) & +0.00224 & +0.00080 & 0.00873 & 11/20
& $+0.00433$ & $[-0.00019,+0.00864]$ & 0.0542 \\
LLM-only, desc. & 2,335 & 855 (36.6) & +0.00256 & \textbf{+0.00338} & 0.00736
& 12/20 & $+0.00190$ & $[-0.00554,+0.00929]$ & 0.6143 \\
\bottomrule
\end{tabular*}
\label{tab:main-factor-quality}
\label{tab:app-candidate-survival}
\label{tab:app-paired-neurankic}
\end{table*}

\subsection{Robustness to Factor Combination and Full Diagnostics}
\label{app:combination-robustness}
\label{app:full-diagnostics}
The same frozen sets of 20 factors are combined by equal-weight
percentile-rank averaging, by direct summation of cross-sectional z-scores
(each factor standardized over tradable stocks on each date without clipping,
with missing contributions set to zero), and by a monthly refitted LightGBM
using standardized inputs. The LightGBM target is the raw sum of
09:30--10:00 VWAP returns from days \(t+1\) through \(t+5\), and only matured
past labels enter each rolling 252-session training window.

Table~\ref{tab:app-full-diagnostics} reports all predictive and portfolio
metrics. \base{} has the largest mean neutralized RankIC under all three
rules; GP-only has a slightly larger neutralized information ratio under
LightGBM. This is robustness of a point-estimate ordering, not evidence that
every pairwise difference is statistically resolved. Under all three rules,
\base{} also has the lowest raw Pearson IC and the lowest long--short
annualized return of the four arms, so its lead is confined to the
neutralized metric (Section~\ref{sec:rq4}). Portfolio-return statistics are
downstream diagnostics and are not used as the primary criterion for
comparing discovery methods.

\begin{table*}[t]
\centering
\footnotesize
\setlength{\tabcolsep}{2.8pt}
\caption{Predictive and portfolio diagnostics under three factor-combination
rules; bold marks the best value per rule. IRs are daily means over daily
standard deviations, not annualized. L/S AR is the annualized
top-minus-bottom-decile spread; long excess AR is the top-decile annualized
return over the tradable equal-weight benchmark.}
\begin{tabular*}{\textwidth}{@{\extracolsep{\fill}}l*{8}{r}@{}}
\toprule
& \multicolumn{2}{c}{Pearson} & \multicolumn{2}{c}{Spearman}
& \multicolumn{2}{c}{Neutralized} & \multicolumn{2}{c}{Portfolio (\%)} \\
\cmidrule(lr){2-3}\cmidrule(lr){4-5}\cmidrule(lr){6-7}\cmidrule(l){8-9}
Method & IC & IR & RankIC & IR & RankIC & IR & L/S AR & Long excess AR \\
\midrule
\multicolumn{9}{@{}l}{\emph{Percentile-rank mean}} \\
\base & +0.00170 & +0.034 & +0.00497 & +0.085
& \textbf{+0.00838} & \textbf{+0.243} & +2.27 & +4.08 \\
GP-only & \textbf{+0.00826} & \textbf{+0.203} & +0.00698 & +0.147
& +0.00002 & +0.001 & \textbf{+10.82} & \textbf{+7.04} \\
LLM-only, no desc. & +0.00473 & +0.107 & \textbf{+0.00817} & \textbf{+0.154}
& +0.00405 & +0.105 & +3.71 & +2.63 \\
LLM-only, desc. & +0.00679 & +0.166 & +0.00503 & +0.106
& +0.00648 & +0.129 & +6.13 & +4.55 \\
\midrule
\multicolumn{9}{@{}l}{\emph{Z-score sum}} \\
\base & +0.00036 & +0.008 & +0.00445 & +0.088
& \textbf{+0.00630} & \textbf{+0.194} & +1.29 & +2.63 \\
GP-only & +0.00574 & +0.171 & +0.00500 & +0.128
& +0.00213 & +0.050 & +5.15 & +3.40 \\
LLM-only, no desc. & +0.00603 & +0.128 & \textbf{+0.00864} & \textbf{+0.149}
& +0.00184 & +0.043 & +3.46 & +2.39 \\
LLM-only, desc. & \textbf{+0.00722} & \textbf{+0.221} & +0.00401 & +0.107
& +0.00169 & +0.045 & \textbf{+8.57} & \textbf{+4.76} \\
\midrule
\multicolumn{9}{@{}l}{\emph{Monthly LightGBM}} \\
\base & -0.00632 & -0.143 & -0.00576 & -0.080
& \textbf{+0.00789} & +0.172 & -6.86 & -3.87 \\
GP-only & \textbf{+0.00149} & \textbf{+0.026} & \textbf{+0.00715} & \textbf{+0.094}
& +0.00782 & \textbf{+0.191} & -0.14 & -0.21 \\
LLM-only, no desc. & +0.00026 & +0.007 & -0.00877 & -0.151
& -0.00565 & -0.172 & -0.61 & \textbf{+1.70} \\
LLM-only, desc. & +0.00030 & +0.011 & +0.00103 & +0.021
& -0.00069 & -0.025 & -4.26 & +1.21 \\
\bottomrule
\end{tabular*}
\label{tab:app-full-diagnostics}
\label{tab:combination-robustness}
\label{tab:app-rank-full}
\label{tab:app-zscore-full}
\label{tab:app-lgbm-full}
\end{table*}

\section{Detailed Controller Protocol and Results}
\label{app:rl-pilot}

\subsection{Implemented Interface and Reward}
\label{app:controller-protocol}
The implemented controller exposes semantic-basis selection, GP-terminal
selection, and GP-operator selection in a fixed order. Each decision has three
registered alternatives, producing 27 complete paths per bank
(Table~\ref{tab:path-code-map}). At the terminal step the controller chooses
24 accounting primitives from a registered 30-field bank, and six retained
semantic factors join the GP input. The complete primitive registry contains
229 point-in-time-reconstructed fields: 69 stock fields, 80
trailing-four-quarter flows, and 80 single-quarter flows.

\paragraph{Screening and redundancy.}
For factor \(f\) and quarter \(j\), quarterly evidence and its selection
magnitude are
\begin{equation}
\begin{aligned}
 IC_j(f)&=\operatorname{corr}_{i:m_{i,j}=1}
  \bigl(x^{(f)}_{i,j},R_{i,j+1}\bigr),\\
 S_{\mathrm{IC}}(f)&=\left|\frac{1}{|T_f|}
  \sum_{j\in T_f}IC_j(f)\right|.
\end{aligned}
\label{eq:ic}
\end{equation}
The first quantity retains direction; the absolute aggregate is used only to
screen candidates, whose direction is then frozen. Redundancy between two
factors is
\begin{equation}
 C(f,g)=\frac{1}{|T_{fg}|}\sum_{j\in T_{fg}}
 \left|\rho^{\mathrm{Spearman}}_j(f,g)\right|.
 \label{eq:corr}
\end{equation}

\paragraph{Quality and reward.}
The selection target \(Q\) averages the best three signed, industry- and
size-neutralized 2022 RankIC values among evaluable candidates. A one-day
signal lag and five-day forward-return label are frozen. The realized
three-step reward is the telescoping increment of
Equation~\eqref{eq:reward}, and it is the actual policy-study measurement.
The total GP budget is fixed across paths; realized costs and failures are
reported separately rather than optimized through a learned penalty.
Accepted trajectories must pass legal-action-mask checks, preserve
point-in-time provenance, produce finite \(Q\) at all four states, satisfy
reward telescoping, and replay the registered execution chain. The two
factorial cohorts C1 and C2 (Table~\ref{tab:cohorts}) contain 60 repeatedly
inspected banks and 1,620 executed paths; the paths are not independent task
replications.


\begin{table}[t]
\centering
\footnotesize
\setlength{\tabcolsep}{3.5pt}
\caption{Implemented path choices. Digits encode semantic basis / GP
terminals / GP operators. The original terminal draw and activity ranking
each select 24 fields from the frozen 30-field bank; activity is the
discovery-period nonzero fraction. Path 201 differs from 211 only at the
terminal decision.}
\begin{tabularx}{\columnwidth}{@{}lXXX@{}}
\toprule
Code & Semantic basis & GP terminals & GP operators \\
\midrule
000 & top-IC / random mix & original 24-field draw & default operator mix \\
211 & random basis draw & top 24 by activity & crossover only \\
201 & random basis draw & original 24-field draw & crossover only \\
\bottomrule
\end{tabularx}
\label{tab:path-code-map}
\end{table}

\subsection{Action Pilot and Replay Checks}
\label{app:rl-action-pilot}
The earlier engineering pilot executed three registered GP terminal choices
on each of three paired banks. The strictly point-in-time reconstruction
repeated all nine executions after rebuilding accounting primitives from
timestamped publication records (Table~\ref{tab:strict-pit-pilot}). Each run
completed three policy decisions, used 24 accounting terminals and six
semantic factors, and passed exact full-chain replay with cached LLM
responses. All 27 decisions passed the action-mask checks, and 18 exact replay
checks per episode yielded 162/162 accepted comparisons. These results
document executor fidelity; they are not independent policy-value estimates.

Each pilot had four finite \(Q\) state values, and all three-decision
sequences satisfied the telescoping identity of Equation~\eqref{eq:reward}.
The terminal-selection action changed the GP input without immediately
creating a new evaluable factor; its immediate \(Q\) increment was therefore
zero, and its effect materialized only after subsequent GP execution. This
delayed reward is one reason a myopic action selector may be insufficient,
but the C1 adaptivity gate shows that long-horizon modeling must still
outperform the fixed-path control empirically.

\begin{table}[t]
\centering
\footnotesize
\setlength{\tabcolsep}{3pt}
\caption{Strict-PIT pilot on three banks. Wall time sums episode durations.
These are engineering checks, not a test of policy superiority.}
\begin{tabular*}{\columnwidth}{@{\extracolsep{\fill}}lrrrrr@{}}
\toprule
Terminals & Runs & Replay & LLM tokens & GP evals & Wall (s) \\
\midrule
Original 24 & 3 & 3/3 & 35,259 & 1,440 & 1,202.4 \\
Activity 24 & 3 & 3/3 & 41,569 & 1,440 & 1,444.4 \\
Diversity 24 & 3 & 3/3 & 39,649 & 1,440 & 1,369.9 \\
\midrule
Total & 9 & 9/9 & 116,477 & 4,320 & 4,016.7 \\
\bottomrule
\end{tabular*}
\label{tab:strict-pit-pilot}
\end{table}

\subsection{Complete-Factorial Audit and Preregistered Comparisons}
\label{app:rl-additional-audit}
Cohort C1 contains 810/810 fully replay-accepted executions, each with four
finite quality states and telescoping reward. Shared action prefixes have
matched pre-decision observations and legal masks. Leave-one-bank-out
Best-Fixed excludes the held-out bank; the Oracle is computed only after
observing every path on the evaluated bank. The first adaptivity gate required
two positive paired mean contrasts (Oracle minus Best-Fixed, state policy
minus Best-Fixed), but the latter was negative: the state policy changed the
fixed path on one bank, unsuccessfully. The post-gate Best-Fixed versus
Original mean \(+0.00501\) is consequently classified as an exploratory
development observation, and path 211 was frozen for transfer.

A versioned follow-up on cohort C2 rebuilt the policy-side encoder from
formula and field information already present in the frozen observation
interface. The 810 C2 source executions passed legal-action,
source-input-hash, and reward-provenance checks; 449 retained a
source-server exact replay. Byte-level full-chain cross-server replay
remained unattainable because the environments differed. A portability
amendment was declared, but it does not retroactively satisfy the original
gate. The policy-side contrast was \(-0.00035\) versus Best-Fixed, so the
revised gate failed. The separately prespecified 211-versus-000 contrast was
available despite that failure; its bank-paired \(+0.00515\) difference is
reported with this audit qualification. Both gates appear by cohort in
Table~\ref{tab:adaptivity-results}.

\subsection{Development Architecture Screen and Ablations}
\label{app:rl-architecture}
\begin{table*}[!t]
\centering
\footnotesize
\setlength{\tabcolsep}{4pt}
\caption{Executed-path \(Q\) contrasts. Development rows give realized 2022
quality on the same 60 repeatedly inspected banks (training-bank additions do
not change this set); their 95\% paired intervals are descriptive after
repeated architecture search. Frozen rows missed their registered valid-pair
denominators; \(\dagger\) marks descriptive 97.5\% intervals. n.r., not
reported.}
\begin{tabular*}{\textwidth}{@{\extracolsep{\fill}}lrrrl@{}}
\toprule
Controller & $Q-Q_{000}$ & $Q-Q_{211}$ & Changed paths & Interval vs.\ 211 \\
\midrule
\multicolumn{5}{@{}l}{\emph{Development: grouped folds on the same 60 C1+C2 banks}} \\
Fixed 211 & $+0.005078$ & $0$ & 0/60 & --- \\
Ridge-FQI & $+0.005400$ & $+0.000320$ & 1/60 & \emph{n.r.} \\
Quality weighted & $+0.005236$ & $+0.000158$ & 20/60 & $[-0.001182,+0.001497]$ \\
Expectile Ridge & $+0.005351$ & $+0.000272$ & 22/60 & $[-0.001229,+0.001774]$ \\
Conservative pairwise & $+0.005295$ & $+0.000217$ & 9/60 & $[-0.000588,+0.001022]$ \\
Two-vote consensus & $+0.005601$ & $+0.000522$ & 16/60 & $[-0.000795,+0.001840]$ \\
AWR MLP (64 train banks) & $+0.005363$ & $+0.000285$ & 36/60 & $[-0.001230,+0.001800]$ \\
AWR MLP (67 train banks) & $+0.005287$ & $+0.000209$ & 37/60 & \emph{n.r.} \\
Exact-tree linear (64 train) & $+0.003597$ & $-0.001481$ & 29/60 & $[-0.002734,-0.000229]$ \\
\midrule
\multicolumn{5}{@{}l}{\emph{Frozen, prospective}} \\
Ridge-FQI, C3 (53/60 valid) & $+0.004180$ & $0.000000$ & 0/53 & --- \\
Two-vote, C4 (26/30 valid) & $+0.003068$ & $-0.000607$ & 4/26 & $[-0.001631,+0.000418]^{\dagger}$ \\
Pairwise, C4 (26/30 valid) & $+0.003068$ & $-0.000607$ & 4/26 & $[-0.001631,+0.000418]^{\dagger}$ \\
\bottomrule
\end{tabular*}
\label{tab:rl-extended-screen}
\label{tab:rl-policy-followup}
\end{table*}

Cohorts C1 and C2 supply 60 pooled banks and 1,620 executed paths. Across
grouped five-fold validation, each fold holds out six banks per cohort, and
the value of the \emph{chosen, executed} path is read only after policy
selection. These are not newly untouched banks: the same set was repeatedly
inspected while selecting algorithms and hyperparameters.

In the larger exploratory architecture search, 28 stagewise-value
configurations, six CUDA MLP variants, conservative, ranking, and ensemble
variants, contextual bandits, residual-value models, and historical-IC and
formula-derived state features were investigated. Stronger function
approximators and additional training banks did not deliver stable
incremental improvement over 211 across cohorts
(Table~\ref{tab:rl-extended-screen}, upper block). A positive point estimate
in a repeatedly screened architecture is not a confirmatory adaptive effect.
The experiment includes neither PPO nor on-policy actor--critic updates. The
conditional-advantage state ablations are promoted to the main text in
Table~\ref{tab:rl-state-ablation}.

\subsection{Frozen-Policy Transfer, Denominators, and Deployment Costs}
\label{app:rl-independent}
The lower block of Table~\ref{tab:rl-extended-screen} reports prospectively
executed frozen policies; they are also summarized by cohort in
Table~\ref{tab:adaptivity-results}. The frozen Ridge-FQI checkpoint selected
211 on all 53/60 locally replay-validated matched banks of C3 after same-bank
retries. Its paired mean versus Original was \(+0.00418\) (descriptive 97.5\%
CI \([+0.00232,+0.00605]\)) and versus fixed 211 exactly zero; the seven
invalid technical pairs prevented the registered denominator.

In cohort C4 (banks 6001--6030), the frozen Two-vote and Conservative Pairwise
policies received identical results on 26/30 complete matched banks. Banks
6001, 6010, 6027, and 6030 failed input-coverage preflight on at least one arm
and were not replaced. The adaptive strategies used 201 on banks 6005, 6006,
6008, and 6016, reducing \(Q\) relative to 211 in every case. Mean fixed
\(211-000\) was \(+0.003675\) (descriptive 97.5\% CI
\([+0.000324,+0.007026]\)), while both adaptive strategies obtained
\(Q-Q_{211}=-0.000607\) (CI \([-0.001631,+0.000418]\)). Deployment means are
in Table~\ref{tab:rl-cost}. All confidence intervals in C3 and C4 are
descriptive because the registered valid-pair denominators were not obtained.

\begin{table}[!htbp]
\centering
\apptablesingle
\caption{Mean per-episode deployment resources on the 26 complete matched C4
banks, excluding offline training and factorial data collection.}
\resizebox{\columnwidth}{!}{%
\begin{tabular}{lrrr}
\toprule
Controller & LLM tokens $\downarrow$ & GP evals & Wall time (s) \\
\midrule
Original 000 & 14,562 & 480 & 213.6 \\
Fixed 211 & 11,367 & 480 & 210.6 \\
Two-vote consensus & 11,531 & 480 & 203.3 \\
Conservative pairwise & 11,531 & 480 & 198.6 \\
\bottomrule
\end{tabular}}
\label{tab:rl-cost}
\end{table}

\subsection{Static GP Budget Feasibility}
\label{app:rl-budget}
An isolated engineering study reused the fixed-211 pre-GP inputs on four
\emph{previously inspected} banks and truncated GP after two of four
populations. GP evaluations decreased from 480 to 240, but bank-level \(Q\)
differences from the full 211 run were \(+0.000779\), \(0\), \(-0.006051\),
and \(0\) (mean \(-0.001318\)). New LLM API calls were disabled during the
truncated reruns, and the final selector fell back to GP fitness rather than
the full-run LLM selector. The comparison therefore changes both budget and
selection logic; it establishes technical feasibility of early stopping and
numerical backfill, \emph{not} an identified reward--cost effect or a learned
\textsc{Stop} policy. Variable-budget allocation and a learned stopping rule
remain future work.
\subsection{Prospective Variable-Budget and Stopping Diagnostic}
\label{app:variable-budget}

\begin{figure}[t]
    \centering
    \includegraphics[width=\linewidth]
    {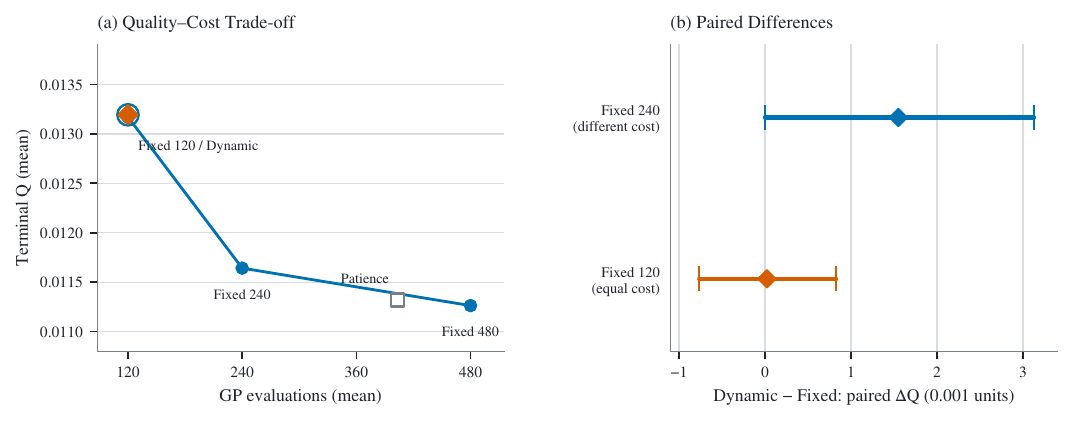}
    \caption{Variable-budget stopping diagnostics on 53
    complete task banks.
    (a) Mean terminal quality versus realized GP evaluations
    across five budget rules.
    (b) Bank-paired quality differences between Dynamic Stop
    and fixed-budget baselines, with descriptive 95\%
    bootstrap confidence intervals.}
    \label{fig:e4-budget-diagnostic}
    \vspace{-0.3cm}
\end{figure}

A prospective study compared fixed GP budgets
(120/240/480), Dynamic Stop, and Patience on 53
of 60 registered banks. Dynamic Stop always stopped
at 120 evaluations, with mean quality 0.013193.
Its matched-budget gain over Fixed-120 was negligible
(+0.000022; 95\% bootstrap CI
[-0.000766, +0.000827]).
The larger difference against Fixed-240
(+0.001551; CI [-0.000001, +0.003128])
confounds budget size with stopping behavior
(Figure~\ref{fig:e4-budget-diagnostic}).
Thus, no adaptive stopping benefit is established.
Learned quality--cost optimization, intermediate
\textsc{Verify}, and successive-halving or
Hyperband comparisons remain unevaluated.

\end{document}